# Semimetal to Topological Surface State transition in $Bi_{0.85}Sb_{0.15}(111)$

S. N. Holmes,[1,*] Y. Gul,[2,†] B. A. Piot,[3] S. Chatterjee,[4,5] P. J. Corbae,[4,5,6] W. J. Yánez-Parreño,[4,5] C. J. Palmstrøm,[4,5,7] and M. Pepper[1,2]

[1]Department of Electronic and Electrical Engineering, University College London, Torrington Place, London WC1E 7JE, UK

[2]London Centre for Nanotechnology, University College London, 17-19 Gordon Street, London WC1H 0AH, UK

[3]Laboratoire National des Champs Magnétiques Intenses, CNRS, LNCMI, Université Grenoble Alpes, Université Toulouse, INSA Toulouse, EMFL, F-38042 Grenoble, France

[4]Department of Electrical and Computer Engineering, University of California, Santa Barbara, CA 93106, USA

[5]Quantum Foundry, University of California, Santa Barbara, CA 93106, USA

[6]Stanford Synchrotron Radiation Lightsource, SLAC National Accelerator Laboratory, 2575 Sand Hill Road, Menlo Park, CA 94025, USA

[7]Materials Department, University of California, Santa Barbara, CA 93106, USA

## Abstract

$Bi_{0.85}Sb_{0.15}(111)$ has a semimetallic band structure that can be tuned in a magnetic field to be either semiconducting or topological surface state-TSS dominant, depending on the device thickness. We show that high magnetic field transport measurements on a series of $Bi_{0.85}Sb_{0.15}(111)$ devices grown by molecular beam epitaxy on InSb(111)-orientation substrates, reveals underlying topological properties of a nontrivial surface state present in layers with thickness ~ 4 bilayers-BL. In thicker films, $Bi_{0.85}Sb_{0.15}(111)$ behaves as a two-dimensional quantum well system showing an integer quantum Hall effect with plateaus from $h/5e^2$ in perpendicular magnetic fields above the semimetal-to-semiconductor transition magnetic field of ~ 15 T. Here h is Planck’s constant and e is the unit of charge. The 4 BL device correspondingly shows a semimetal-to-TSS transition in applied perpendicular magnetic field, at the same transition magnetic field as the 100 BL device, leaving one band of surface states at $\bar{\Gamma}$ the center of the surface projected Brillouin zone. This nontrivial TSS has a measured geometric Berry phase of $\pi$. The fundamental field of the Shubnikov-de Haas oscillations is the same in both the 100 BL and the 4 BL devices, $41.2 \pm 0.4$ T corresponding to a single carrier type, electron density of $2.0 \times 10^{12}$ $cm^{-2}$ irrespective of the occupancy being in quantum well states or the TSS. As the devices are rotated in magnetic field from perpendicular orientation, the ratio of the Zeeman energy to cyclotron energy increases with the Zeeman energy gaps closing at odd filling factors. The spin- resolved Landau levels have crossed at this point with the ratio of the Zeeman energy to cyclotron energy $1.6 \pm 0.1$ for electronic TSS states. The TSSs have similar Landé spin g-factor, effective mass and semimetal-semiconductor transition properties to the bulk $Bi_{0.85}Sb_{0.15}$ band structure.

*corresponding author: stuart.holmes@ucl.ac.uk

[†]work performed at the Quantum Foundry, University of California, Santa Barbara, USA

**E-mail addresses**

| | |
|---|---|
| S. N. Holmes | stuart.holmes@ucl.ac.uk |
| B. A. Piot | benjamin.piot@lncmi.cnrs.fr |
| S. Chatterjee | shirshendu@ucsb.edu |
| P. J. Corbae | pjcorbae@slac.stanford.edu |
| W. J. Yánez-Parreño | wyanez@ucsb.edu |
| Y. Gul | y.gul@ucl.ac.uk |
| C. J. Palmstrøm | cjpalm@ucsb.edu |
| M. Pepper | michael.pepper@ucl.ac.uk |

**ORCID iDs**

| | |
|---|---|
| S. N. Holmes | https://orcid.org/0000-0002-3221-5124 |
| B. A. Piot | https://orcid.org/0000-0003-4858-2452 |
| S. Chatterjee | https://orcid.org/0009-0001-4914-4668 |
| P. J. Corbae | https://orcid.org/0000-0002-2259-5557 |
| W. J. Yánez-Parreño | https://orcid.org/0000-0002-9088-2590 |
| Y. Gul | https://orcid.org/0000-0003-2851-1374 |
| C. J. Palmstrøm | https://orcid.org/0000-0003-4884-4512 |
| M. Pepper | https://orcid.org/0000-0003-3052-5425 |

# I. INTRODUCTION

## A. Topological insulator behavior

Noisy Intermediate-Scale Quantum (NISQ) technology will benefit from having topologically protected qubit device schemes that offer improved coherence properties over existing technology with reduced influence from inherent disorder [1]. In fact, three-dimensional (3D) topological insulator devices [2-4], particularly those outlined recently in Ref. [5] can be engineered to form charge qubits with the promise of significantly fault-tolerant NISQ operation, building on an implicit topological protection. Dissipation-less spin-currents [6] leading to low power electronics would also be an attractive application for topological insulators along with magnetic random access memory devices [7]. The particular 3D topological insulator $Bi_{1-x}Sb_x$ identified by [7] was first predicted to show TSS behavior in Ref. [8-10] and there have been several experimental developments since then, initially from Ref. [11,12] that has led to quantification of the dispersion in the two-dimensional (2D) surface states using a combination of Angle Resolved Photoemission Spectroscopy (ARPES) and tight binding, or density functional theory, band structure calculations [13-15]. However, several unresolved questions relating to the topological surface state properties still remain for $Bi_{1-x}Sb_x$ that are addressed in this paper. The questions are related to the conducting charge type in the surface states for the semimetallic band structure that complicate a straightforward interpretation at low magnetic field for the Hall and Shubnikov-de Haas effects. The spin dependent properties of these surface states have already been analyzed by spin-sensitive Mott polarimetry, Ref. [12] and spin-polarized ARPES [13,14,16] in zero magnetic field. A further unanswered question is confirmation of the predicted non-zero geometric Berry phase carried by the surface charge, from transport measurements of devices in high magnetic field. A finite Berry phase of $\pi$, for example is desirable to limit state decoherence through back-scattering in the case of NISQ-relevant devices. An impediment to both these problems and solutions has been partly the high material disorder in BiSb in thin film form, thicknesses < 40 nm or 100 BL when grown on InSb(111). A further problem that we discuss in this publication is a semimetallic alignment of surface states that complicates a single carrier type analysis in the measured electrical properties. The type of electrical behavior is also critically dependent on the film thickness stabilized as an integer number of BL.

## B. BiSb electronic properties

It was previously established that BiSb has a semimetallic band alignment [17, 18]. The conduction band (at the high-symmetry L-point) has an $L_a$ symmetry and the valence band $L_s$ symmetry, characteristic of the topological properties found in elemental Sb, a strong topological insulator [9]. The energy gap at the bulk L-point is ~ 30 meV [18] and this gap can be increased by reducing the thickness 100 BL to 4 BL through quantum confinement as reported in Ref. [14]. Three dimensional topological insulators are characterized as having spin-polarized, two-dimensional, metallic surface states that can be described with a $Z_2$ topological invariant [3]. The $Bi_{1-x}Sb_x$ alloy system is part of this group of materials with two spin-polarized surface states ($S_1$ and $S_2$) for alloy composition (x) in the range: $0.07 < x < 0.20$, see Ref. [16]. Figure 1a shows a schematic diagram of bulk states near the chemical potential with Fig. 1b showing the projected two-dimensional (111) surface of $Bi_{0.85}Sb_{0.15}$. The two surface states $S_1$ (close to $\bar{\Gamma}$) and the $S_2$ band of hole states are shown along the $k_x$ direction towards the high symmetry point $\bar{M}$. This band of hole-states is 6 fold degenerate. There are potentially pockets of $S_1$ states at $\bar{M}$ which would have the same 6 fold degeneracy [8, 10]. The surface states have an odd number of crossings with the chemical potential, leading to topologically protected boundary states [3]. The $S_1$ and $S_2$ surface states discussed in Ref. [13, 16] have the following properties: (1) they are spin-polarized; (2) have a Berry phase of $\pi$; (3) emerge from the projected bulk valence band (VB) continuum at $\bar{\Gamma}$ (T bulk states, see Fig. 1a); (4) they connect either with the VB ($S_2$) or the conduction band (CB) at $\bar{M}$ ($S_1$) which are L states in the bulk, (5) they have a nontrivial topology with an imposed odd number of crossings with the chemical potential. Tight binding models of BiSb and ARPES [9] predicts that the surfaces are semi-metallic with electron pocket at $\bar{\Gamma}$ and 6 hole pockets towards $\bar{M}$ [13] that is confirmed by ARPES [11, 12].

## C. Semimetal to semiconductor transitions

This transition can be seen in molecular beam epitaxy (MBE) grown, elemental Bi where the transition is driven by layer thickness. It was established that the transition occurred at ~ 30 nm in Bi due to quantum confinement [19]. The work in Ref. [19] studied the concentration of electrons and holes at high temperature in modest magnetic fields (< 7 T). This type of transition can also be seen in inhomogeneous semiconductor structures such as the semimetallic, type II band alignment present in the combination of InAs/GaSb heterostructures where magnetic field, InAs quantum well thickness or applied hydrostatic pressure can facilitate the transition [20, 21]. In the work reported in the paper here, the transition to semiconducting behavior is driven by the spin-polarized band edge shifts of the semimetallic band structure in an applied magnetic field. The content outline in the rest of this paper is the following. In Sec. II we present details on the MBE growth of $Bi_{0.85}Sb_{0.15}$/InSb(111), device processing and the experimental measurement systems. We then present details of the electrical transport measurements, predominantly performed at the Laboratoire National des Champs Magnétique Intenses involving 35 T magnetic fields in Sec. III. We show that high magnetic fields can reveal the semimetallic-to-semiconducting or semimetallic-to-TSS transitions depending on the film thickness and the nontrivial Berry phase properties of devices that are 4 BL thick. Section IV is then further discussion of the experimental high magnetic field data with Sec. V an overall summary and conclusion to the work.

## II. EXPERIMENTAL DETAILS

### A. Molecular Beam Epitaxy and device processing

MBE was used to grow large area $Bi_{0.85}Sb_{0.15}$ films on InSb(111)B (the Sb-terminated surface) substrates, see Ref. [14]. X-ray diffraction ($2\theta$ scans) confirmed that the layers were epitaxial, single orientation films. It was shown in Ref. [15] that MBE of Bi(111) produces thin films with a strong epitaxial bond to the InSb(111)B surface breaking inversion symmetry. The MBE growth of Bi and $Bi_{0.85}Sb_{0.15}$ on InSb(111) wafers results in a Sierpinski triangle structure in both cases [14, 15] indicating a similar bonding arrangement for both materials with the first layer, the wetting layer, forming the fractal structure [22].

The thickness (as an integer number of BL) was calibrated using Rutherford backscattering spectrometry. Film thickness is an important parameter in determining what states are present in thin film $Bi_{0.85}Sb_{0.15}$ devices. This point is discussed in Ref. [13, 14]. The wafers used in this study have the following thicknesses: 100 BL (41 nm), 30 BL (12 nm), 4 BL (1.6 nm), 2 BL (~ 0.8 nm); several wafers with these thicknesses have been measured by ARPES in Ref. [14]. Devices were processed using standard optical lithography, with a wet etch of HCl:$H_2O$ and then Ti-Au, non-alloyed ohmic contacts. The total conducting channel length from source to drain contacts was 1200 μm and the channel width was 80 μm. The geometric length-to-width ratio for the longitudinal voltage contacts was between 3.1 and 8.5 dependent on which set of ohmic contacts were used. The devices are summarized in Table I. The processed devices were initially measured at 1.5 K and then in a dilution refrigerator at 20 mK with comparatively low magnetic fields (between 8 to 12 T) for basic device functionality in the semimetallic regime. The n-type InSb substrate is conducting up to ~1 T and a magnetic field induced freeze out ensures no contribution at higher fields from current shunting through the substrate [23]. Six wafers of $Bi_{0.85}Sb_{0.15}$/InSb(111) orientation were used with ten Hall bar devices fabricated in total. A subset of devices showing magneto-transport oscillations at 1.5 K were then investigated further at high field; we report on two devices that were measured at 35 T in this publication.

## B. Transport measurements

Static magnetic fields available in the LNCMI laboratory are now at 38 T in a purely resistive polyhelix magnet [24] with base temperature < 100 mK and in-situ device rotation from rotation angle $\theta = 0^o$ (perpendicular orientation) to $\theta = 90^o$, (magnetic field in-plane only). The rotation angle is determined from a mechanical micrometer calibration and that is confirmed in-situ with a measurement of the low magnetic field (B) Hall effect constant ($R_H$) with B < 10 T in the 2-dimensional systems being measured. In-situ rotation of devices in high magnetic fields in a dilution fridge has been used previously for high Landé g-factor, InGaAs-based devices [25] and zero Landé g-factor $Al_xGa_{1-x}As$ quantum wells [26], uncovering spin-dependent properties in both references.

Constant AC currents were used, either 10.0 or 20.0 nA at low frequency < 20 Hz. Voltage preamplifiers were used for $\rho_{xx}$ and $\rho_{xy}$ signals with a gain of 40 dB in a bandwidth of 1 kHz. SR830 Stanford lock-in amplifiers were then used with a 300 mS integration time constant. The inadvertent mixing of $\rho_{xx}$ and $\rho_{xy}$ components in the device at high field can occur and this effect is reduced by averaging positive and negative field sums of $\rho_{xx}$ and averaging the difference in the case of $\rho_{xy}$. This was done at an angle of $27^o$ to quantify the problem, which appeared mainly in the Hall effect signal for the 4 BL device, while other signals were predominantly pure $\rho_{xx}$ or $\rho_{xy}$ with the correct symmetry on reversing the field direction. There were occasional losses of contacts to the devices on the mechanical in-situ rotation, however a level of redundancy is built into the Hall bar structure and alternative contacts could then be used. In thinner $Bi_{0.85}Sb_{0.15}$ layers (2 BL devices) a capacitive signal is seen where a phase angle up to -90° develops during the measurement. This data is not presented in this publication, although the fundamental field of the magneto-oscillations is very similar to the 100 BL and 4 BL devices.

A calibrated $RuO_2$ (ruthenium oxide) thermometer was used to directly measure the temperature in the sample space. The measurement temperature was < 100 mK, ensured by using magnetic field sweep rates < 1 T/minute. No sweep rate dependent features were seen in $\rho_{xx}$. In-situ rotation of the device to a new set angle ($\theta$) from the perpendicular orientation was done systematically at the termination of the high magnetic field up sweep, so that the device would then recool to < 100 mK on the down field, reset sweep.

### C. Electrical noise evaluation

The influence of random noise levels was reduced by coadding multiple magnetic field sweeps with a predominantly normal noise distribution being observed. In fact, noise can come from several sources including less-than-ideal ohmic contacts. The contacts were selected based on small phase angles with respect to the AC excitation current. Capacitive signals were seen with several contact configurations, particularly in the 2 BL device with a voltage phase angle close to $-90^{o}$. This was remedied by selecting alternative ohmic contacts or discarding this data as systematic noise dominated. The 4 BL and 100 BL devices showed a linear electrical response to AC excitation currents with phase angles, typically $< 2°$ reported in this work.

## III. ELECTRICAL MEASUREMENTS

### A. High magnetic field

Figure 2a and 2b show $\rho_{xx}$ and $\rho_{xy}$ to 35 T perpendicular magnetic field for the 100 BL device. Integer Landau level filling factors ($\upsilon$) are indicated at $\rho_{xx}$ minima, with clear dissipation-less electron states at $\upsilon = 3, 4, 5$. The low field data < 1 T shows a current shunting effect through the n-InSb substrate but then freezes out at higher magnetic fields. In Fig. 2b. Hall plateaus are indicated from $h/5e^2$ to $h/2e^2$ and fit experimentally within ~1% which is the accuracy level determined by the current, set as a circuit boundary condition to be either 10.0 or 20.0 nA at zero magnetic field. The *peaks* in $\rho_{xy}$ between quantized plateaus at half integer filling factors are due to mixing of $\rho_{xy}$ signals through parallel conducting states in the bulk. The dotted lines are least square fits to the low field Hall constant ($R_H = d\rho_{xy}/dB$), 522 $\Omega$/T and the high field value 314 $\Omega$/T determined from the centers of the quantized plateaus in $\rho_{xy}$. At low magnetic field, the Hall constant is given by Eq. (1), where N is the electron sheet density and P is the hole sheet density, e is the unit of charge:

$$R_H = \frac{1}{e(N-P)} \tag{1}$$

The compensated electron density, $N-P$ is $1.23 \pm 0.04 \times 10^{12}$ $cm^{-2}$ from Eq. (1) in the semimetallic-low field region. Equation (1) approximates the limiting case where the mobilities of the electrons and holes have similar values. However in a Bi nanowire it was reported [27] that the electron and hole mobilities varied by up to a factor of ~ 4 when determined from Shubnikov-de Haas effect measurements, limiting the applicability of Eq. (1). In the semiconducting regime > 15 T, there is no hole conduction contribution as the bulk band of states has dropped below the chemical potential, with $N = 1.99 \pm 0.04 \times 10^{12}$ $cm^{-2}$. In this regime dissipation-less $\rho_{xx}$ signals appear as well as a quantum Hall effect in $\rho_{xy}$. The fundamental field ($B_f$ defined as $\upsilon = 2$) of the magneto-oscillation is $41.2 \pm 0.6$ T with clear minima in $\rho_{xx}$ at integer filling factors. The carrier density is determined from the fundamental field from Eq. (2):

$$N = g_s g_v \frac{e}{h} B_f \tag{2}$$

where $g_s$ is the spin degeneracy = 2 (with the spin degeneracy being removed at high field) and $g_v$ is the valley degeneracy = 1. The carrier density from Hall and the Shubnikov-de Haas effect agree with $g_v = 1$. In the semimetallic region < 15 T (this is $B_T$ the characteristic transition field), $P = 0.76 \pm 0.08 \times 10^{12}$ $cm^{-2}$ from the band of hole states. Any influence of further electron states in $\rho_{xx}$ appears to be minimal or absent. There is no evidence for any degeneracy being removed at high magnetic field and this is characteristic of conducting states with $g_v = 1$.

Figure 2c shows $\rho_{xx}$ for the 4 BL device. There is oscillatory structure in $\rho_{xx}$ below ~10 T that is not visible on this scale. The Shubnikov-de Haas effect in $\rho_{xx}$ above 15 T shows the transition to TSS dominance with a characteristic fundamental field of $40.9 \pm 1.3$ T. This is identical (within the $\pm 1.3$ T error bar) to $B_f$ in the 100 BL device, i.e. the carrier density in the TSS is identical to the carrier density in the quantum wells states formed in the thin film $Bi_{0.85}Sb_{0.15}$, as discussed in Ref. [28]. Clear Shubnikov-de Haas effect maxima can be seen at electron integer filling factors, $\upsilon = 3, 4, 5$. The feature in $\rho_{xx}$ at electron filling factor 6 is obscured in the semimetallic regime due to the influence of a parallel hole conduction. This interpretation is clearer in Fig. 2d where the Landau level filling factors for the electron states are plotted as a function of the position in 1/B for the 100 BL and the 4 BL devices. In the 4 BL device the minima in $\rho_{xx}$ are at half-integer filling factors as a result of the $\pi$ Berry phase. In a plot of the integer filling factors for the 4 BL device, the intercept (at $1/B = 0$) is 0.5 and corresponds to a phase of $\pi$. A least square fit to the gradient and intercept gives the fundamental field as 41.2 T in good agreement with a Fourier transform of the oscillations in $\rho_{xx}$ and the quantum Hall effect (filling factors), see Table I.

Figure 3 shows $\rho_{xx}$ and $\rho_{xy}$ in the 4 BL device, where an inadvertent mixing of resistivity components (due to the contact geometry) has been removed, as described in Sec. II B. The field axis scale is the total magnetic field with the device rotated to $\theta = 27^{\circ}$ from the perpendicular field orientation. Integer filling factors are shown above $B_T$ which is shifted to 17 T total field at this angle. $\rho_{xx}$ shows clear maxima at integer filling factors due to the $\pi$ Berry phase. Below $B_T$ the semimetallic Hall constant is $198 \pm 17\ \Omega/T$ corresponding to $N-P = 3.18 \pm 0.28 \times 10^{12}\ cm^{-2}$ from Eq. (1). Above $B_T$, $\rho_{xy}$ is reduced in the TSS region from 17 to 26 T with no quantum Hall plateau. There are narrow peaks in $\rho_{xy}$ at ½ integer filling factors caused by intermixing of the different resistivity components through the bulk. However, $\rho_{xy}$ in the 4 BL device does not show any quantum Hall plateau in the TSS regime, in fact the Hall effect is quenched with $\rho_{xy} = 288 \pm 4\ \Omega$ at $\upsilon = 5$ and $215 \pm 15\ \Omega$ at $\upsilon = 4$ showing quasi-minima, not quantum Hall related features.

## B. In-situ rotation measurements

Figure 4 shows $\rho_{xx}$ for the 100 BL device in total field sweeps to 35 T. The independent variable in Fig. 4 is perpendicular field, $B \times \cos(\theta)$. Each field sweep is taken at a different rotation angle up to $\theta = 57^{o}$, as indicated. The semimetal to semiconductor transition is shown at a perpendicular field of ~ 15 T. Landau level filling factors are shown for the electron states in the semiconducting region with $\upsilon < 5$. Filling factor 6 is shown but is already in the semimetallic regime. The Zeeman energy gap in the density of states at the odd filling factors decreases with increasing parallel magnetic field component, decreasing to zero for $\theta$ between $35.2^{o}$ and $39.5^{o}$; this is discussed further in Sec. IV. As the device is rotated in-situ, the ratio of the Zeeman to cyclotron energy changes until at a critical angle ($\theta_c$), the following relationship, Eq. (3) is satisfied:

$$\hbar \frac{eB\cos\theta_c}{m^*} = \frac{1}{2} g \mu_B B \tag{3}$$

Equation (3) describes the situation at $\upsilon = 3$ and $\upsilon = 5$ when the gap in the density of states has closed on rotating the device by angle ($\theta$) to the perpendicular field direction, i.e. the $0^{\uparrow}$ state (0, 1, 2 are spin-dependent Landau level quantum numbers) is coincident with the $2^{\downarrow}$ state. In Eq. (3) g is the electron (or hole) Landé spin g-factor, $\mu_B$ is the Bohr magneton and $m^*$ is the electron (or hole) effective mass. B is the total applied field value. The factor of ½ is because the spin-split Landau levels $0^{\uparrow}$ and $1^{\downarrow}$ have already crossed for the $\upsilon = 3$ gap to close. This is shown schematically in Fig. 5. The notation in Fig. 5 is 0, 1, 2… for the Landau level quantum numbers and $\uparrow$, $\downarrow$ for the z component of the spin quantum number. The $\upsilon = 3$ gap closes at $\theta_c = 39.5 \pm 2.5°$ and the gap at $\upsilon = 5$ closes at $\theta_c = 35.2 \pm 1.8°$; this gives the following relationship from Eq. (3) that $g\frac{m^*}{m_e} = 3.2 \pm 0.2$ independent of $\theta$, where $m_e$ is the free electron mass. The error bar for $\theta_c$ represents the range for the two values of $\theta_c$ determined at filling factors 3 and 5. $\theta_c$ is filling factor dependent but this behavior cannot be quantified from this set of experimental data. After determining $\theta_c$ from this measurement, the ratio of the Zeeman energy to the cyclotron energy for electron states in $B_{i0.85}Sb_{0.15}$ is $1.6 \pm 0.1$ associated with the $<111>$ surface vector. The Zeeman contribution to the band edge shifts in the transition from semimetal to semiconductor behavior is $1.6\times$ the cyclotron energy shift; this is discussed further in Sec. IV. In-situ rotation of the 100 BL device shows a clear quantum Hall plateau developing at $\upsilon = 6$, with the plateau at $\upsilon = 7$ in the semimetallic regime absent.

Figure 6 shows the $\rho_{xx}$ signal in the 4 BL device as it is rotated to the same angles as the 100 BL device up to a total magnetic field of 35 T. The transition to the TSS dominance is at the same critical magnetic field for the loss of semimetallic behavior, $B_T$ as the 100 BL device. The main difference in Fig. 6 to the 100 BL device data shown in Fig. 4 is the dominant Berry phase of $\pi$ with $\rho_{xx}$ minima in the Shubnikov-de Haas effect at half integer filling factors. The maxima in $\rho_{xx}$ are at integer filling factors for the TSS states. The Zeeman gaps at $\upsilon = 3$ and 5 close at a similar rotation angle in the 100 BL and the 4 BL device with the ratio of the Zeeman energy to the cyclotron energy for electron TSS states in $B_{i0.85}Sb_{0.15}$ $1.6 \pm 0.1$ associated with the $<111>$ surface for magnetic fields applied along [111] vector.

The behavior of the $\upsilon = 3$ gap with an increasing Zeeman energy contribution can be seen in Fig. 7. This shows the $\rho_{xx}$ extrema structure position in perpendicular field either side of the $\upsilon = 3$ feature for both the 100 BL and the 4 BL devices, plotted as a function of $1/\cos(\theta)$, where $\theta$ is the rotation angle from the perpendicular orientation. The critical angle for the $\upsilon = 3$ gap closing occurs at $1/\cos(\theta) = 1.26 \pm 0.04$ leading to the determination of $\theta_c$ as already stated. There is no evidence of anti-crossing of the states involved although this could be a possibility if there were a high level of Rashba coupling in the band structure, see Ref. [25].

# IV. DISCUSSION

## A. Electron and hole carrier densities

In perpendicular magnetic field there is a transition from semimetallic behavior for both the 100 BL and 4 BL devices. With applied magnetic fields along [111] perpendicular to the plane of the device, this transition is at 15 T and is defined in the (100 BL) quantum well system when $\rho_{xx}$ goes to 0 with quantized Hall plateaus in $\rho_{xy}$ that are clearly defined at quantized values of $h/\upsilon e^2$. In the case of the TSS (4 BL) a clear nontrivial Berry phase of $\pi$ develops in the Shubnikov-de Haas effect in $\rho_{xx}$. In the applied field orientation B, close to being in-plane, there is only a residual bulk conduction in the oscillatory magnetoresistance irrespective of the device thickness, with identical fundamental fields for the 100 BL and 4 BL devices. In the 100 BL device $N = 1.98 \times 10^{12}$ $cm^{-2}$ from the quantum Hall effect (> 15 T) with agreement from the Shubnikov-de Haas oscillation fundamental field. In the semimetallic regime $N-P$ is measured ($1.23 \times 10^{12}$ $cm^{-2}$) in the Hall effect where $N-P = 1.23 \times 10^{12}$ $cm^{-2}$ with $P = 0.75 \times 10^{12}$ $cm^{-2}$. This band of holes is from the bulk, behaving as a two-dimensional quantum well device at 100 BL thickness. In the 4 BL device, $N = 1.98 \times 10^{12}$ $cm^{-2}$ in magnetic fields > 15 T, identical to the 100 BL device, although there is no quantum Hall effect for comparison of carrier densities in this device or evaluation of non-dissipative transport properties. In the semimetallic region $N-P = 3.18 \pm 0.28 \times 10^{12}$ $cm^{-2}$ from the Hall effect; this requires a higher electron density in the semimetallic region compared to the 100 BL device. In the 4 BL device $N = (3.18 \times 10^{12} + P)$ $cm^{-2}$ with P unknown here. These additional electron states in the 4 BL device in the semimetallic regime could be:

(1) Associated with $S_1$ along the $\bar{\Gamma}$ to $\bar{M}$ direction with electron pockets close to $\bar{M}$. The presence of these states in thin layer $Bi_{0.85}Sb_{0.15}$/InSb(111) has already been identified in ARPES measurements [14].

(2) Associated with states $S_1$ at the $\bar{\Gamma}$ point but it is unclear why we lose them in high field as $N = 1.98 \times 10^{12}$ $cm^{-2}$ and they don’t contribute to a Shubnikov-de Haas effect signal in $\rho_{xx}$.

(3) Formed in the bulk, although the bulk states visible for the 100 BL device have a similar density to the 4 BL device. Bulk conduction is discussed in Sec. IV C below.

(4) The two $Bi_{0.85}Sb_{0.15}$ surfaces both host TSSs and both surfaces contribute carriers which would appear as a degenerate electronic system. Assuming the hole density in the 4 BL device is the same as the 100 BL device, i.e. $0.75 \pm 0.07 \times 10^{12}$ $cm^{-2}$, then the density of electrons in the semimetallic region is $3.93 \pm 0.35 \times 10^{12}$ $cm^{-2}$ in the 4 BL device. This would indicate that the loss of electron states in the TSS regime is $1.95 \pm 0.42 \times 10^{12}$ $cm^{-2}$, which is approximately half the total electron density measured in the semimetallic regime. This argument does rely on P being equal in both wafers, with the evidence for this being the similar perpendicular magnetic field transition from semimetallic to semiconducting states. Each surface in a topological insulator does not necessarily host the same carrier concentration, with the expectation that the electrostatics are different at each interface. Having two layers in parallel with different concentration should induce two series of quantum Hall plateaus, however this is not observed. For close concentrations some distortion of the $\rho_{xx}$ peaks would be expected and this is partially seen in Fig. 2c. The two TSSs with the similar carrier density on each $Bi_{0.85}Sb_{0.15}$ surface, i.e. surface 1, the InSb/ $Bi_{0.85}Sb_{0.15}$ interface and surface 2, the $Bi_{0.85}Sb_{0.15}$/vacuum interface, can explain the factor of two difference in carrier density from the Hall effect and the Shubnikov-de Haas effect. If the surfaces have the same density then any degeneracies would not be observed at high fields (and appear as structure in $\rho_{xx}$) as this is a parallel conduction problem. If there is hybridization between the two surfaces in the 4 BL device then the system would behave as one TSS not two parallel conductors, so Eq. (2) behaves as if $g_v = 2$ for the TSSs. The $S_1$ surface states are at $\bar{\Gamma}$ the center of the Brillouin zone. The 6-fold degenerate $S_1$ states towards $\bar{M}$ are depopulated and there is no evidence of a valley degeneracy removal that would have been expected for a 6 fold degenerate state at high magnetic field.

The 100 BL and 4 BL wafers were grown in the same MBE reactor but are likely to have different background doping levels due to different substrate preparations used in the separate growth campaigns, although the 100 BL and 4 BL devices do have similar carrier densities at high field. Table I is a summary of the carrier densities in the $Bi_{0.85}Sb_{0.15}$ devices from the Hall effect and the high magnetic field Shubnikov-de Haas effect.

## B. Hybridization gap

Electron transport close to the $\bar{\Gamma}$ point for the $S_1$ states is above any hybridization gap that may have formed from the two-surfaces, due to the high chemical potential in the case of the 4 BL device. The dispersion of these states (with energy E and wavevector k) can be described with a hybridization gap according to Eq. (4):

$$E(k) = \pm\sqrt{\left(\hbar v_g k\right)^2 + \Delta^2} \tag{4}$$

where $2\Delta$ is the hybridization gap, $v_g$ is the carrier velocity and $\hbar$ is Planck’s constant divided by $2\pi$. The Dirac point in the surface state $S_1$ is at $\bar{\Gamma}$ in the surface Brillouin zone and these Dirac fermions form the TSS that is characterized by having a $\pi$ Berry phase with linear dispersion. The experimental data presented here does not show this gap as the chemical potential is higher in the band, although the fabrication of gated devices could elucidate this effect in possible future measurements. As a comparison, in closely spaced GaAs, double quantum wells, the hybridization of the individual quantum well states then behaves as a single band of charge in the quantum Hall transport regime, see Ref. [29].

## C. Quantum Hall effect

The quantum Hall effect that is clearly observed in the 100 BL device and reported in Sec. III is quenched in the 4 BL TSS. There is no quantum Hall effect in the 4 BL device that could be described as corresponding to a half-integer effect in high magnetic field. As a comparison, in the 3D topological insulator $(Bi_{1-x}Sb_x)_2Te_3$, plateau in $\rho_{xy}$ at filling factors $(\nu+\nu'+1)$ from the two surface contributions can be observed. Here $\nu$ and $\nu'$ are 0, ±1, ±2,… and they represent the individual layer filling factors for the two surfaces, see Ref. [30]. Graphene shows a half integer quantum Hall effect, see Ref. [31] and this is characteristic of a Dirac fermion band structure with linear dispersion in momentum with spin and valley degeneracy as described by Eq. (4).

The influence of the bulk band structure from the $Bi_{0.85}Sb_{0.15}$ can be seen for a rotation angle of 80º, see Fig. 8a and 8b, that show $\rho_{xx}$ for the 100 and 4BL devices up to 35 T. At this angle the perpendicular field is ~ 6 T at the full field of 35 T. The oscillatory structure in $\rho_{xx}$ observed here is not dependent on device thickness which is a characteristic of the bulk Shubnikov-de Haas effect in Bi, see Ref. [27] for example. In comparison to Ref. [16] the influence of the bulk is revealed in Fig. 8, where the fundamental field of the oscillatory structure is 9 T. This is a feature from the Fermi surface, where the cross-sectional area of the Fermi surface perpendicular to the applied field direction determines the fundamental field of the oscillation. This fundamental field is equal in both the 100 BL and 4 BL devices. The filling factor as a function of 1/B is shown in Fig. 8c with a 9 T fundamental field. An alternative interpretation of this observation for in-plane parallel fields is that a diamagnetic shift of the 2D bands (either the quantum well states or the TSS) is producing a quasi-oscillatory structure due to a parallel magnetic field dependent density of states. The subband edges shift in parallel magnetic field ($B_{||}$) by an energy given by Eq.(5):

$$E(B_{||}) = \frac{e^2 B_{||}^2 <Z^2>}{2m^*} \tag{5}$$

where $<z^2>$ is the mean extent of the (square of the) electron or hole wavefunction in the out-of-plane or z-growth direction. This can be observed as a diamagnetic Shubnikov-de Haas effect [32] for the case of a multi subband structure, such as a surface confined layer or a potential arising from a $\delta$-doped layer for example, with each confined subband having a different characteristic spatial extent $<Z^2>$. Although the diamagnetic band edge shift in the 4 BL device is ~ 4.5 meV (at 20 T), this alternative interpretation of the oscillatory magnetoresistance structure for the $B_{||}$ orientation does not change the fact that there is a bulk contribution to the conductivity in the devices.

### D. Spin polarized Landau levels

This cross-over of bands closing the odd minima gaps means that the cyclotron energy is ½ the Zeeman energy when the gap closes, see Fig. 5. Figure 5 shows the order of spin-polarized Landau levels in $Bi_{0.85}Sb_{0.15}$ determined from the in-situ rotation measurements in high magnetic fields. The $\upsilon = 3$ gap has closed at $\theta_c = 39.5 \pm 2.5°$ with the gap at $\upsilon = 5$ closing at $\theta_c = 35.2 \pm 1.8°$, this gives the following relationship from Eq. (3) that $g\frac{m^*}{m_e} = 3.2 \pm 0.2$. From this relationship the ration of the Zeeman energy to the cyclotron energy for electron states in $B_{i0.85}Sb_{0.15}$ is $1.6 \pm 0.1$ associated with the $<111>$ surface vector. This experimental observation agrees with the known bulk mass and bulk g-factors in BiSb alloys. If g is ~ 100, Ref. [33] then $m^* = 0.032 \pm 0.002 \times m_e$. and if g were ~ 250, then $m^* = 0.009 \pm 0.001 \times m_e$ with both possibilities physically reasonable. These number are consistent for established values for thin film $Bi_{0.85}Sb_{0.15}$ devices, albeit with an acknowledgment that $m^*$ and g are anisotropic and the determination here is from a rotation measurement away from the [111] direction. The results reported in Ref. [33] for effective masses and g-factors are for hole states although electron states are commented on. A semimetal-to-semiconductor transition in high magnetic fields has been reported for $Bi_{0.96}Sb_{0.04}$, see Ref. [34] although this represents a 3D effect rather than 2D, so there is consequently no quantum Hall effect for comparison to the 100 BL device presented in this publication.

## V. SUMMARY AND CONCLUSIONS

We have presented evidence for semimetallic to semiconducting and semimetallic to topological surface state dominant transitions in applied magnetic field for $Bi_{0.85}Sb_{0.15}$/ InSb(111) devices with 100 BL and 4 BL thickness respectively. The electronic Fermi surface has similar cross-sectional area at high magnetic field for the two thicknesses, with $B_f = 41.2 \pm 0.4$ T from the Shubnikov-de Haas effect corresponding to an electron carrier density of ~ $2 \times 10^{12}$ $cm^{-2}$. The transition magnetic field between the two phases is 15 T for both devices where hole states corresponding to bulk (quantum well) states or the topological surface hole states $S_2$ are depopulated at high magnetic field, showing the bulk and surface state correspondence that has been discussed throughout this paper.

The 100 BL device behaves as a quantum well showing characteristics of a two-dimensional electronic system with well-defined quantum Hall plateaus at high field in $\rho_{xy}$ for integer filling factors. The 4 BL thick device at high field shows the properties of topological surface state dominated behavior from conducting electron $S_1$ states at the surface $\bar{\Gamma}$ point. A Berry phase of $\pi$ is observed for these $S_1$ states with characteristic maxima in $\rho_{xx}$ at integer filling factors in comparison to the minima in $\rho_{xx}$ for the case of the 100 BL device where no Berry phase is contributing. The electron $S_1$ states have no additional valley degeneracy that is removed at high magnetic fields.

In-situ rotation of the devices in applied magnetic field has provided information on the ratio of Zeeman to cyclotron energies, resulting in $g\frac{m^*}{m_e} = 3.2 \pm 0.2$, from the Zeeman energy gap for $\upsilon = 3$ closing at $\theta_c = 39.5 \pm 2.5°$. In perpendicular magnetic field the ratio of Zeeman energy to cyclotron energy is $1.6 \pm 0.1$ and this behavior is identical within the experimental errors for both the quantum well states and the topological surface states. For in-plane magnetic fields there is a Shubnikov-de Haas effect oscillation in $\rho_{xx}$ that could be a diamagnetic subband shift effect or coming from a bulk contribution in both the 100 BL and 4 BL devices. This explains the absence of true quantum Hall states in the case of the 100 BL device.

The dominant Berry phase of $\pi$ in the case of the topological surface state $S_1$ can be utilized in NISQ devices based on $Bi_{0.85}Sb_{0.15}/InSb$ where potential back scattering effects would limit the coherence of states. The influence of the hole surface state $S_2$ is removed at high magnetic field although this effect could be minimized at lower fields for practical devices by quantum confinement or electrostatic gating.

# ACKNOWLEDGMENTS

This work was supported by LNCMI-CNRS, member of the European Magnetic Field Laboratory (EMFL). We acknowledge financial support from the U.S. Department of Energy under Award No. DE-SC0019274 for the MBE growth and sample characterization at the University of California Santa Barbara, USA. We thank Qianhao Zhan, Yuelin Xue, Haomin Wang for assistance with device packaging and electrical assessment of devices.

# DATA AVAILABILITY

The data that support the findings of this study are openly available at the following URL, https://doi.org/10.5281/zenodo.20579997

# AUHOR DECLARATIONS

## Conflict of interest

The authors have no conflicts of interest to disclose.

# Tables

| device | semimetallic Hall constant $R_H$ ($\Omega$/T) | semimetallic N-P ($\times 10^{12)}$ ($cm^{-2}$) | semiconducting $B_f$ (T) (1)<br>N ($\times 10^{12}$ $cm^{-2}$) | semimetallic P ($\times 10^{12}$ $cm^{-2}$) | semimetallic N additional ($\times 10^{12}$ $cm^{-2}$) |
| --- | --- | --- | --- | --- | --- |
| 100 BL (41 nm) | 506±16 (2) | 1.23±0.04 | $B_f$:41.2±0.6<br>1.98±0.03 | 0.75±0.07 | 0 |
| 4 BL (1.6 nm) | 198±17 (2) | 3.18±0.28 | $B_f$: 40.9±1.3<br>1.98±0.06 | (3) | >1.2 |

Table I. Electronic transport properties of the $Bi_{0.85}Sb_{0.15}$ devices.

Notes:

(1) $B_f$ is the fundamental field of the Shubnikov-de Haas oscillation, the perpendicular magnetic field at which the Landau level filling factor is 2.

(2) the error bars are determined from the normal distribution of repeated measurements and for different contact configuration measurements.

(3) see discussion of this quantity in Sec. IV.

# Figures

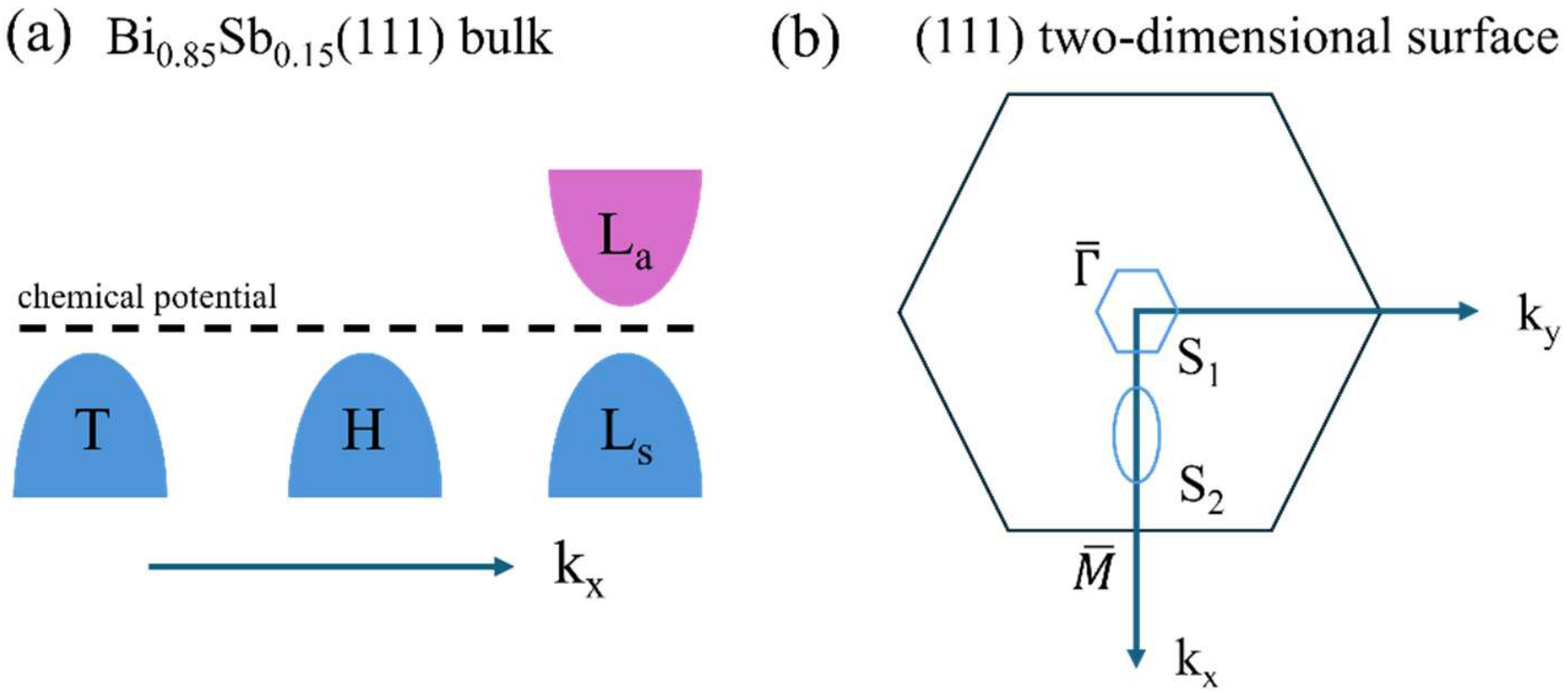

FIG. 1. (a) schematic representation of the bulk band structure of $Bi_{0.85}Sb_{0.15}$ (111) where T and L refer to high symmetry points in the bulk Brillouin zone. $L_a$ states are antisymmetric and form the conduction band; $L_s$ states are symmetric and form the valence band in the bulk. The valence band T states project to $\bar{\Gamma}$ and L projects to $\bar{M}$ on the (111) surface. H bulk valence band states project to states along $\bar{\Gamma}$-$\bar{M}$ on the surface. (b) schematic representation of the (111) surface projected Brillouin zone of $Bi_{0.85}Sb_{0.15}$ showing the two surface states $S_1$ and $S_2$.

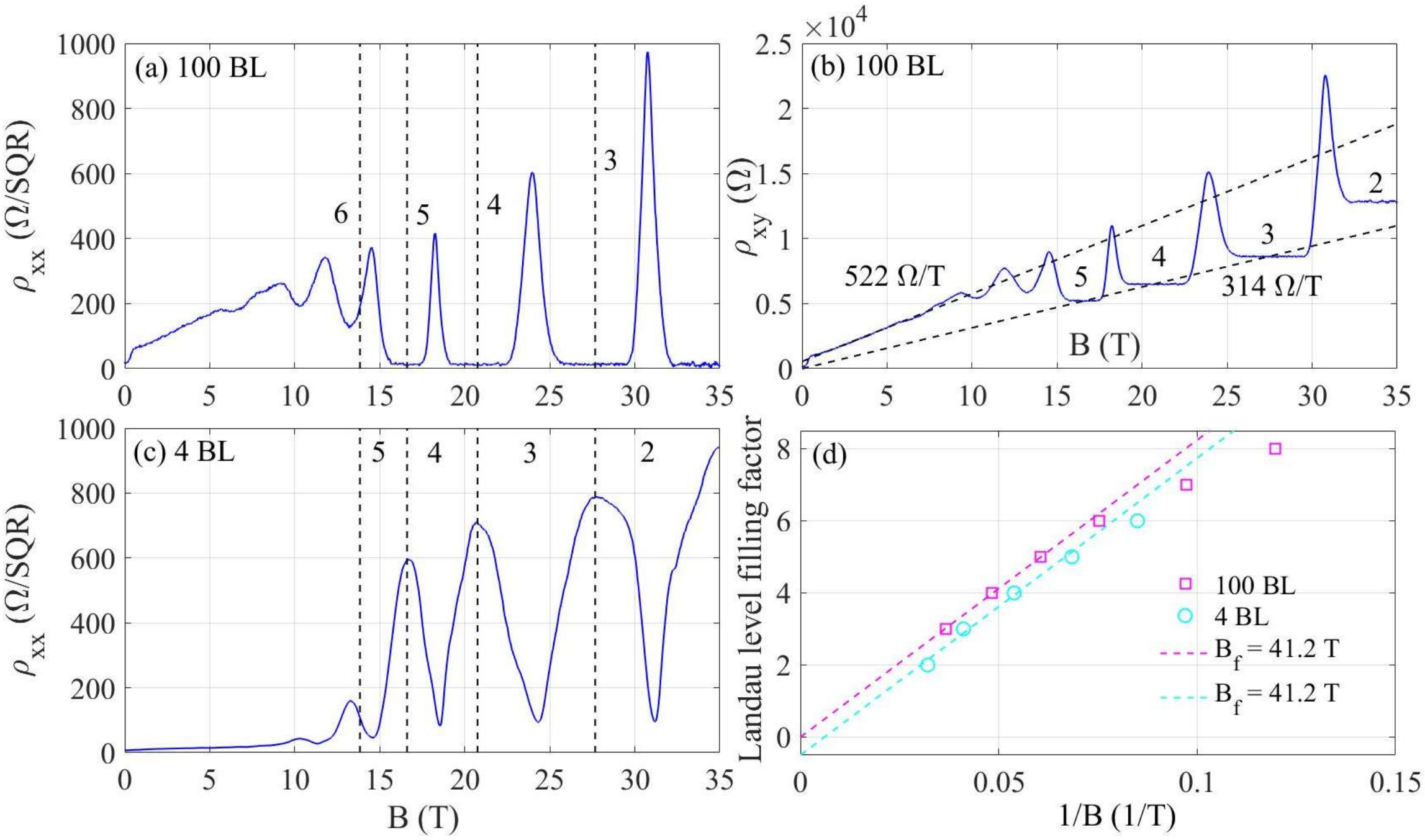

FIG. 2. (a) $\rho_{xx}$ and (b) $\rho_{xy}$ for the 100 BL thick device in perpendicular field at 100 mK temperature. The integer filling factors are shown as the vertical dotted lines from 3 to 6. These are determined from the two-dimensional electron gas states in the 100 BL device. There is mixing of $\rho_{xx}$ and $\rho_{xy}$ in through the bulk and hence the peaks in $\rho_{xy}$ before the plateaus. The InSb substrate acts a current shunt below 1 T but is then insulating at higher fields. The Hall constants are shown: 522 Ω/T in the semimetallic regime and 314 Ω/T in the semiconducting regime. (c) $\rho_{xx}$ for the 4 BL thick device. The integer filling factors are shown with a clear phase shift. (d) Landau level filling factor as a function of 1/B position for minima in $\rho_{xx}$. The fundamental field is at 41.2 T for both devices. The deviation from linearity is at the semimetal-to-semiconductor transition, $1/B \sim 0.067\ T^{-1}$ with a clear Berry phase of $\pi$ for the 4 BL device, extrapolating to -0.5 at $1/B = 0$.

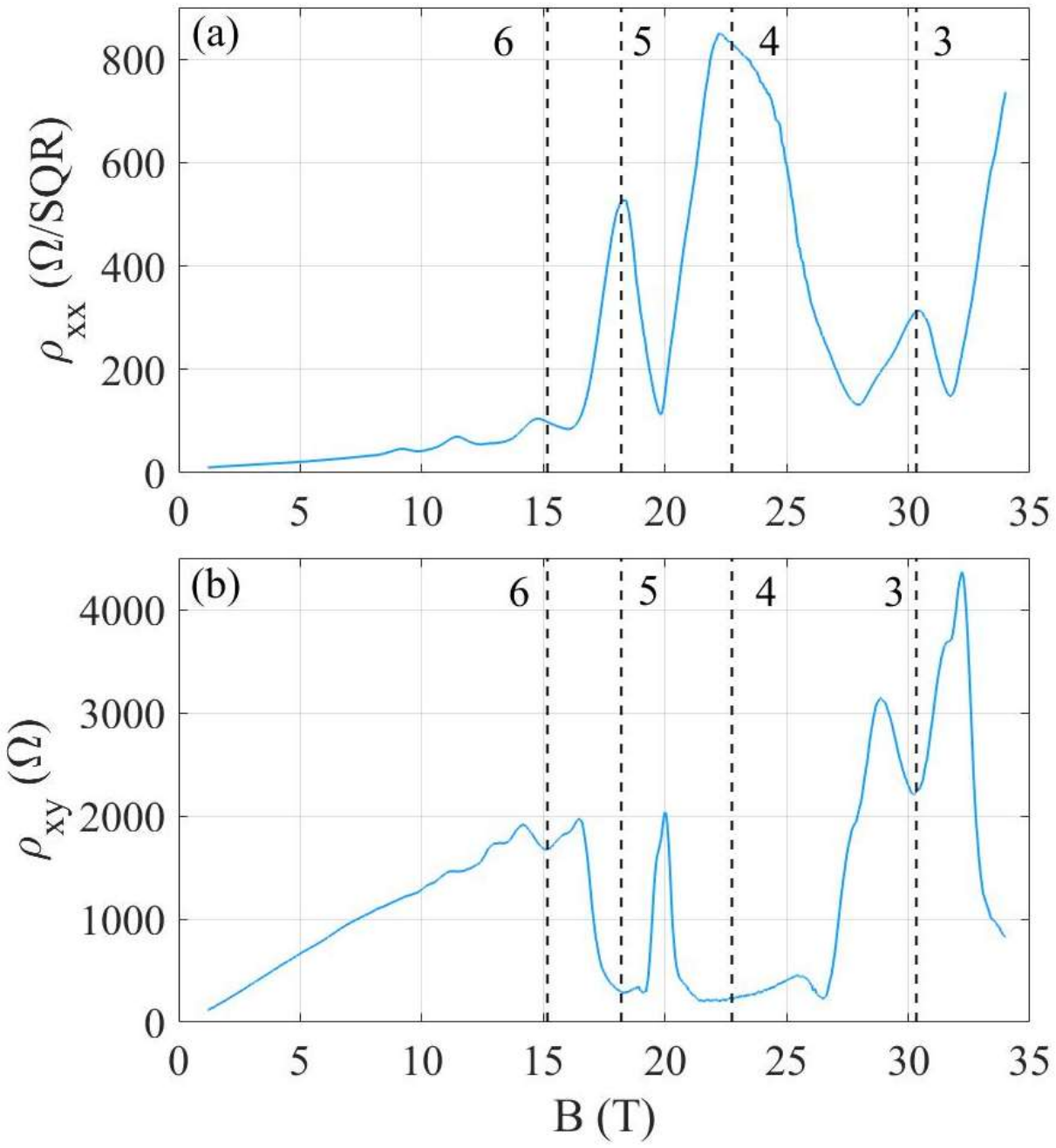

FIG. 3. (a) $\rho_{xx}$ and (b) $\rho_{xy}$ against total magnetic field for the 4 BL device with a rotation angle of 27°. Positive and negative field sweeps have been used to symmetrize the Hall effect signal. Integer filling factors are shown. The Hall effect is suppressed in the TSS regime above ~ 15 T perpendicular field (~ 17 T total field at $\theta = 27^{\circ}$).

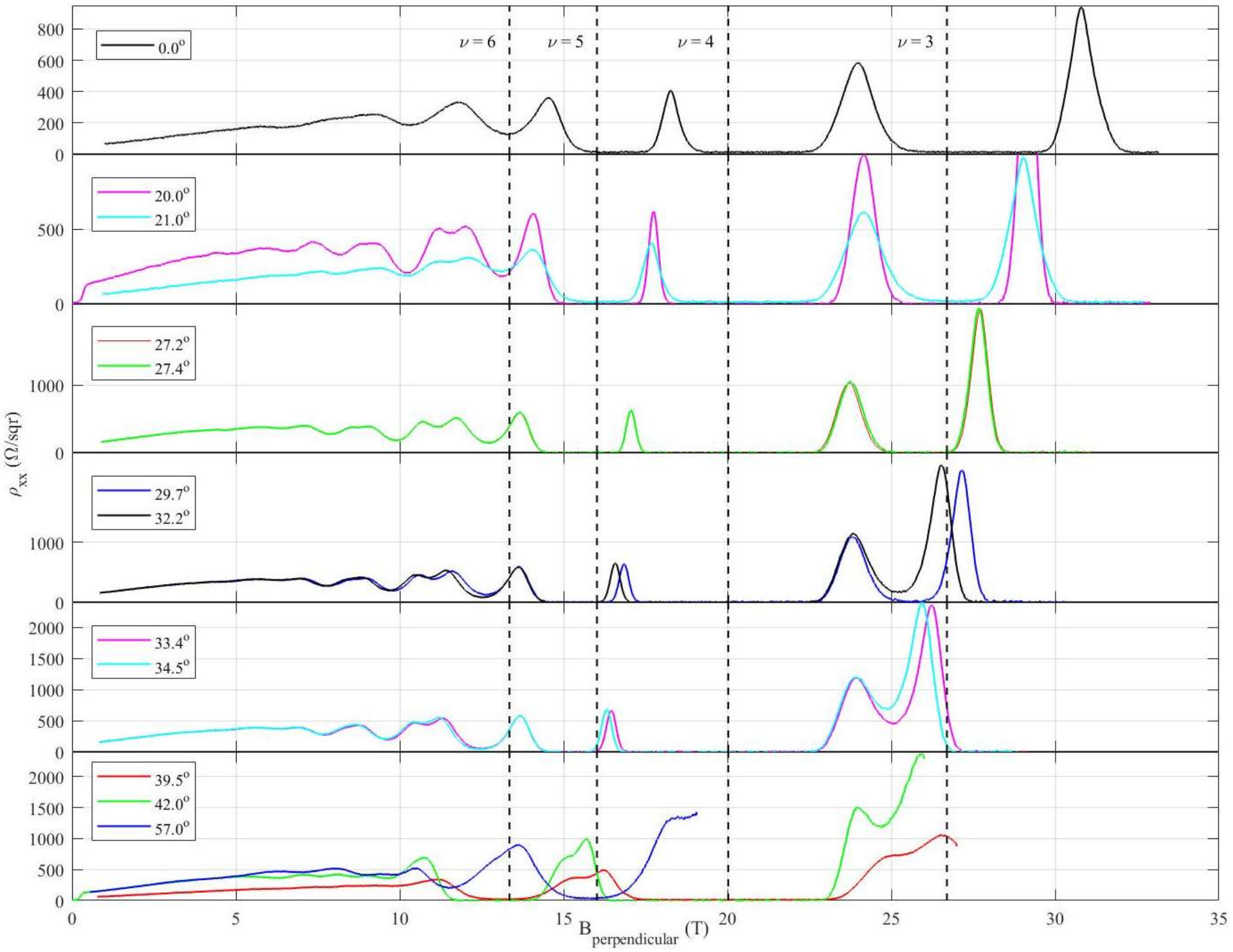

FIG. 4. $\rho_{xx}$ from the 100 BL device as a function of perpendicular magnetic field as it is rotated to 57° from perpendicular. The closing of the Zeeman energy gap at filling factor 3 and 5 is clearly seen. The semimetallic regime is up to 15 T.

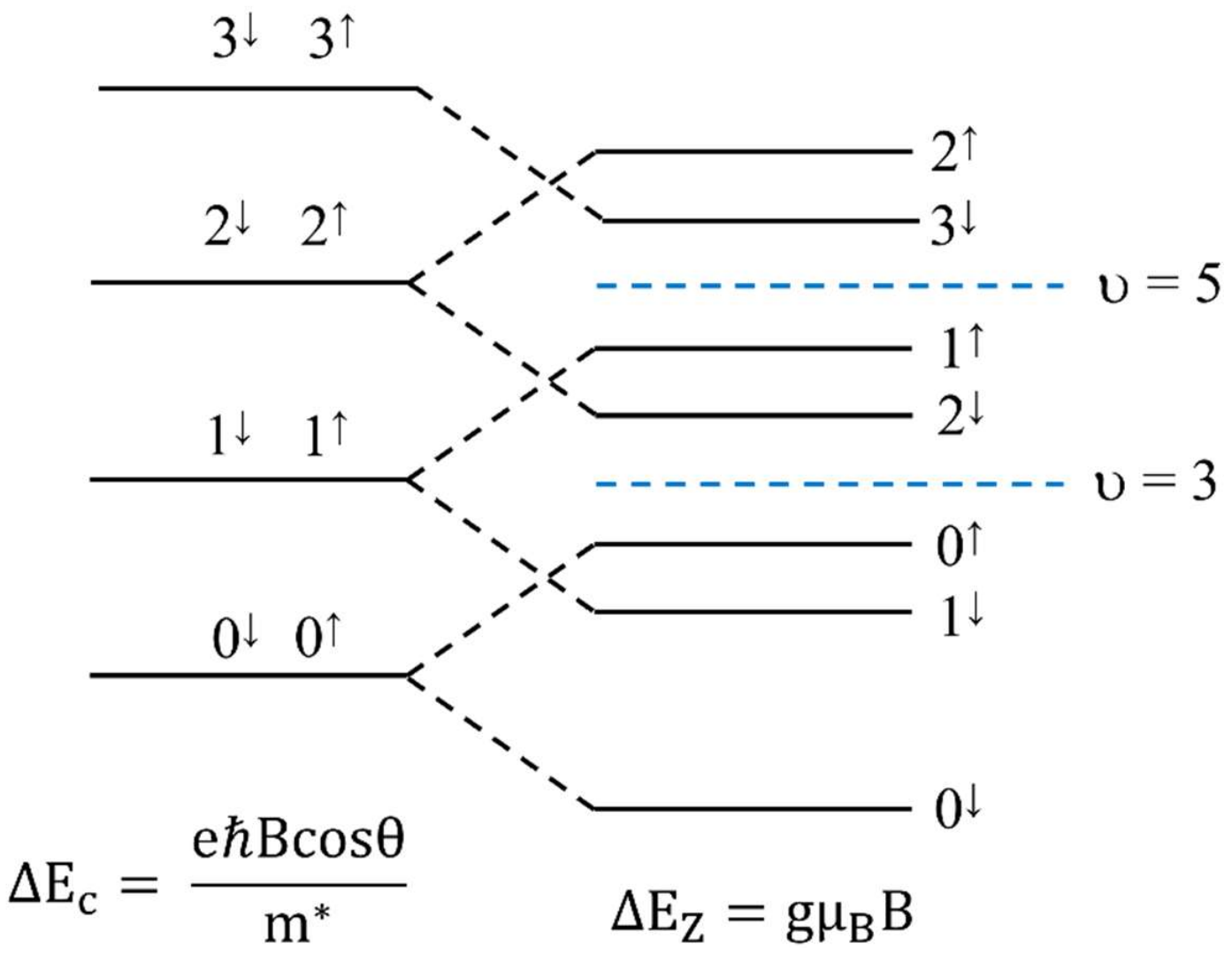

FIG. 5. A schematic of the Landau level structure from zero Zeeman energy on the left ($\Delta E_c$ is cyclotron energy) to a finite Zeeman energy ($\Delta E_Z$) on the right. $\Delta E_Z/\Delta E_c = 1.6 \pm 0.1$ at $\theta = 0^o$.

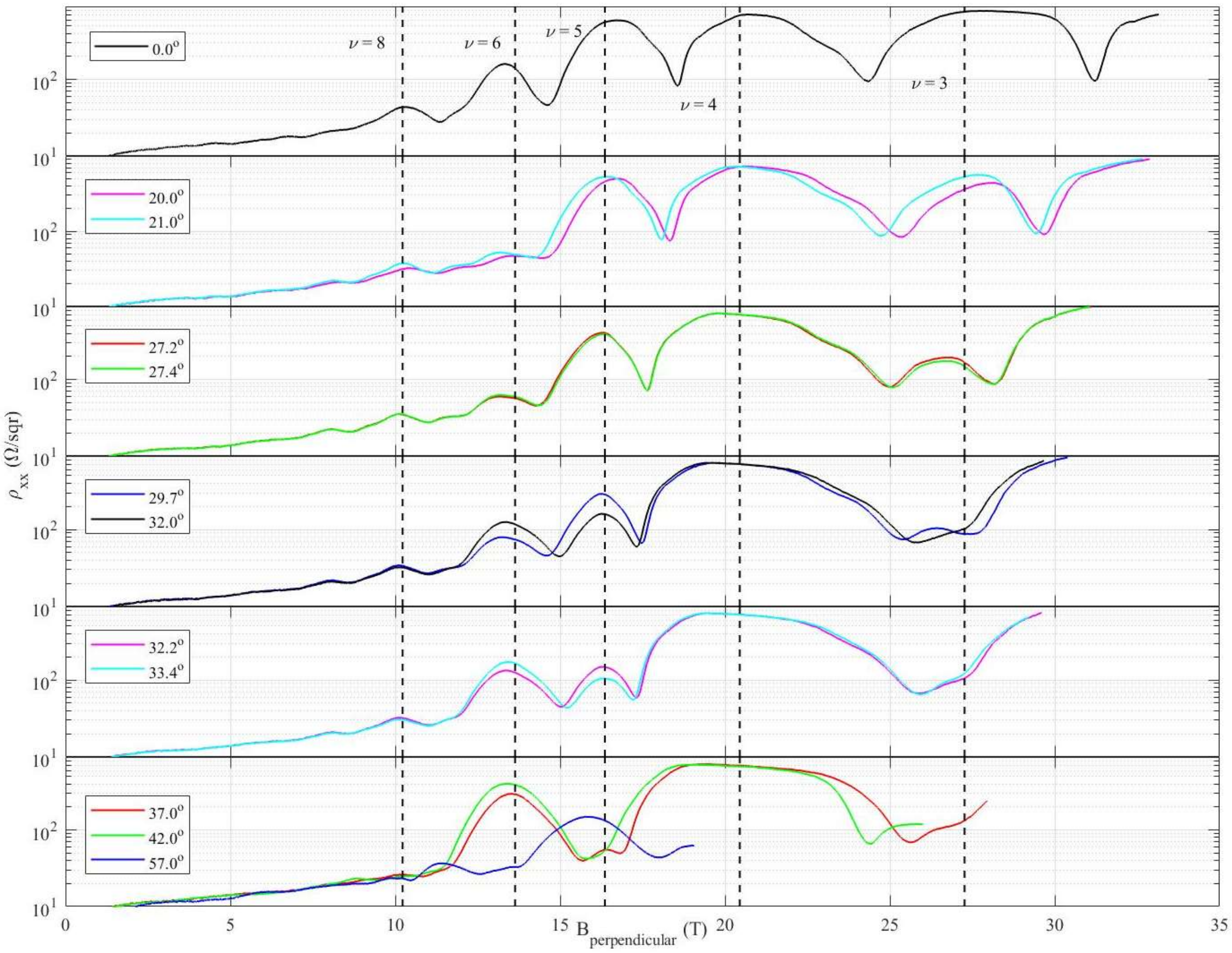

FIG. 6. $\rho_{xx}$ from the 4 BL device as a function of perpendicular magnetic field as the device is rotated round to 57° 100 mK. The y-axis is a logarithmic scale to show a clearer picture of the oscillatory structure in the semimetallic regime. The semimetallic regime is up to 15 T.

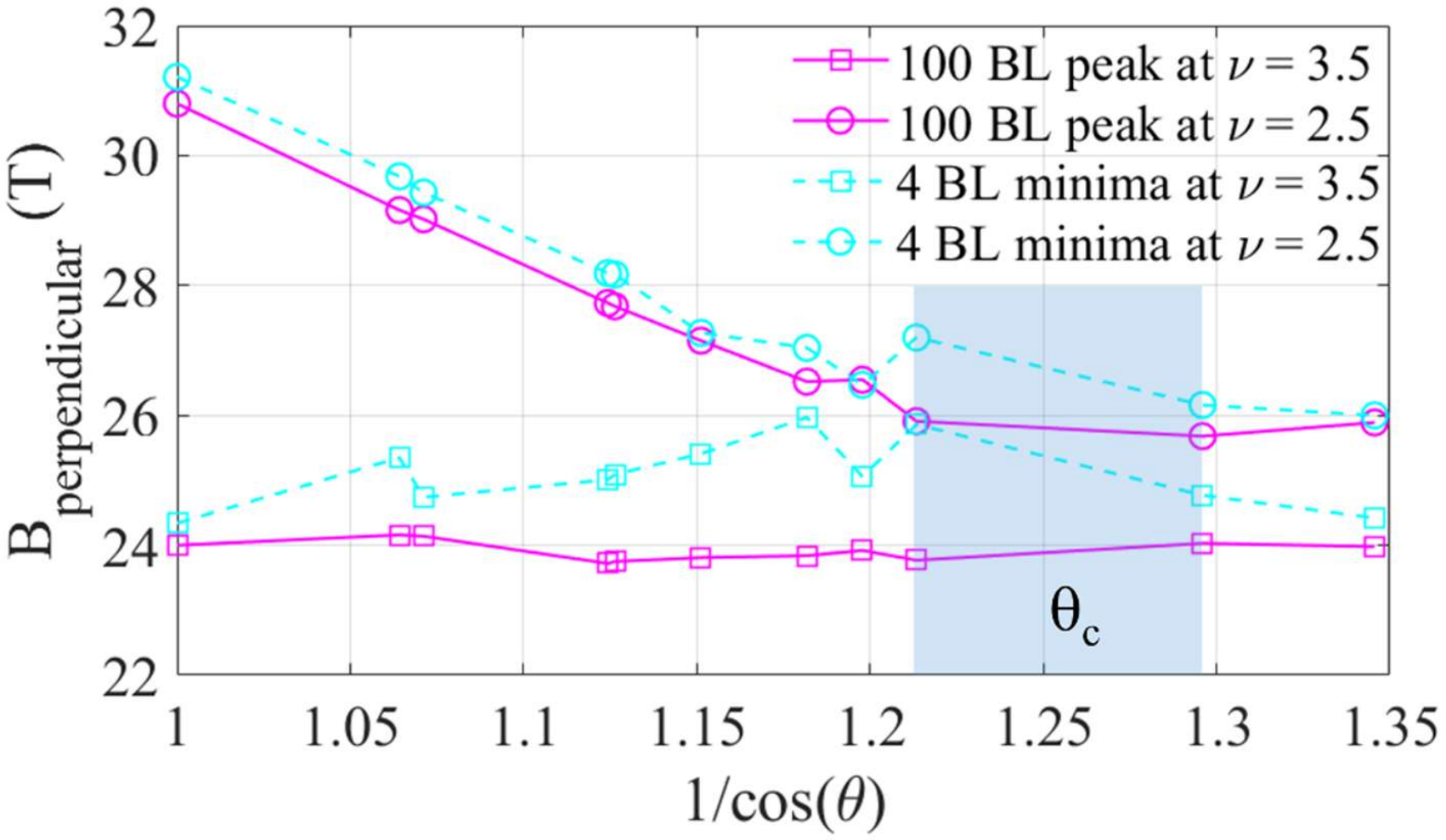

FIG. 7. The extrema in perpendicular field positions for $\rho_{xx}$ at filling factors approximately 2.5 and 3.5 (maxima in this case) either side of the $\upsilon = 3$ minima in $\rho_{xx}$ for the 100 BL device and the minima in $\rho_{xx}$ for the 4 BL device. $1/\cos(\theta_c) \approx 1.26 \pm 0.04$, with the blue area showing the experimental error from the determination of $\theta_c$.

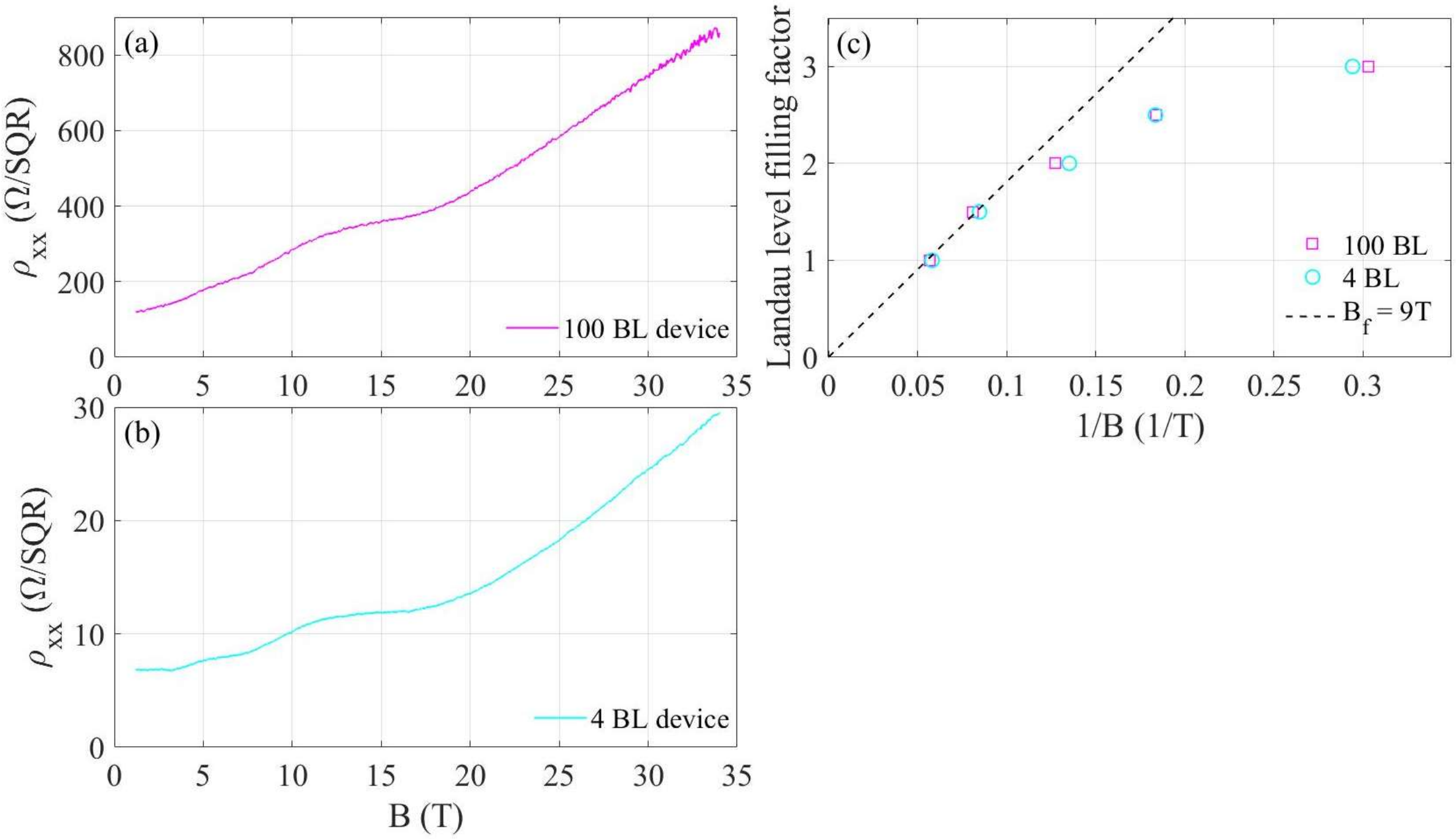

FIG. 8. (a) $\rho_{xx}$ in the 100 BL device for the field applied at $\theta = 80^o$. (b) $\rho_{xx}$ in the 100 BL device for the field applied at $\theta = 80^o$. A Shubnikov-de Haas effect signal coming from the bulk band structure is evident that is still influenced by the semimetallic nature of the bulk band structure. (c) Landau level filling factor as a function of extrema 1/B positions in total magnetic field.